\documentclass[twocolumn]{article}

\usepackage[T1]{fontenc}
\usepackage{amsmath,amssymb}
\usepackage{mathptmx}   
\usepackage[a4paper,left=0.8in,right=0.8in,textheight=682pt,columnsep=18pt]{geometry}
\usepackage{graphicx}
\usepackage{booktabs}
\usepackage{xcolor}
\usepackage[font=footnotesize]{caption}
\usepackage{titlesec}
\usepackage[numbers,sort&compress]{natbib}
\usepackage[colorlinks=true,linkcolor=blue,citecolor=blue,urlcolor=blue]{hyperref}

\titlelabel{\thetitle.\quad}
\titleformat*{\section}{\normalsize\bfseries}
\titleformat*{\subsection}{\normalsize\itshape}

\newcommand{\doi}[1]{\href{https://doi.org/#1}{doi:#1}}

\newcommand{\dd}{\mathrm{d}}
\newcommand{\chat}{\hat{c}}
\newcommand{\rph}{r_{\mathrm{ph}}}
\newcommand{\MP}{M_{\mathrm{P}}}

\title{\Large Optical Imprints of Einstein–Weyl Black Holes in the Quantum Gravitational Effective Action}
\author{\normalsize Vinod Singh$^{a}$, Ritesh Pandey$^{b}$, Priyanka Rawat$^{c}$, Shubham Kala$^{b,}$\thanks{Corresponding author.}\\[1.5ex]
{\footnotesize\itshape $^{a}$Department of Physics, Government Post Graduate College New Tehri, Tehri Garhwal, 249001, Uttarakhand, India}\\
{\footnotesize\itshape $^{b}$Centre for Space Research, North-West University, Potchefstroom, 2520, South Africa}\\
{\footnotesize\itshape $^{c}${Independent Researcher, Dehradun, 248005, Uttarakhand, India}}}

\date{}

\begin{document}

\maketitle
{\renewcommand{\thefootnote}{}\begin{NoHyper}\footnotetext{\textit{Email addresses:} \texttt{vinodsinghgpr@gmail.com} (Vinod Singh), \texttt{riteshphy0@gmail.com} (Ritesh Pandey),
\texttt{priyankaishugpr@gmail.com} (Priyanka Rawat),
\texttt{shubhamkala871@gmail.com} (Shubham Kala)}\end{NoHyper}}

\begin{abstract}
Quantum gravity corrections at second order in curvature, described by the Vilkovisky--DeWitt unique effective action, admit static black hole-like solutions beyond Schwarzschild that are known only near the horizon. We study their null geodesics and light deflection. Because the Ricci scalar vanishes
for static black holes, the problem reduces to Einstein--Weyl gravity with a massive spin-2 mode, whose mass is fixed by the
renormalisation-group-invariant Weyl coupling. Quadratic near-horizon data underestimate the photon-sphere radius by about one tenth near the bifurcation from Schwarzschild and fail to locate it deeper along the branch. We therefore construct the global, asymptotically flat solutions by two-sided shooting and
follow the non-Schwarzschild branch below the bifurcation, where it is known to be linearly unstable. Every solution has a single photon sphere. Compared with Schwarzschild at the same ADM mass, the shadow is larger above the bifurcation, with a ratio that grows without bound as the mass tends to zero, and smaller
below it by up to about one sixth; light bending is correspondingly stronger and weaker. Weak-field deflection acquires a short-range Yukawa correction from the spin-2 mode. Subject to astrophysical uncertainties, the Event Horizon
Telescope shadow of Sgr~A$^*$ disfavours most of the branch above the bifurcation. Physically, shadows and lensing probe the global strong-field geometry, which near-horizon data alone cannot determine, and can therefore distinguish these solutions from Schwarzschild black holes of the same mass and constrain the Weyl coupling of the quantum effective action.
\end{abstract}
\\


\section{Introduction}
\label{sec:intro}

Horizon-scale images of supermassive black holes, such as that of Sgr~A$^*$ obtained by the Event Horizon Telescope (EHT) \cite{EHT:2022SgrA1}, have made the region within a few gravitational radii of a black hole accessible to observation. The boundary of the dark shadow in such an image is fixed by the unstable circular photon orbits, and hence by the spacetime metric alone \cite{Perlick:2021aok}. The bending of light by black holes is likewise understood analytically from the weak-field regime to the strong-deflection regime near the photon sphere, including for sources and observers at finite distance \cite{Iyer:2006cn,Amore:2006mc,Virbhadra:2008ws,Bozza:2010xqn,Ishihara:2016sfv,Ono:2017pie,Uniyal:2018ngj,Ono:2018jrv,Ono:2019hkw,Tsukamoto:2022uoz,Tsukamoto:2022tmm}. The photon sphere, the shadow and the deflection angle are therefore natural quantities with which to compare the black holes of modified or quantum-corrected gravity with those of general relativity \cite{EHT:2022SgrA6,Liu:2020ola,Konoplya:2019xmn,Vagnozzi:2022moj,Jiang:2023img,Ali:2024ssf,Kala:2025fld,Pantig:2024lpg}. Recent studies have further explored the optical properties of black holes in various gravitational backgrounds, particularly in the presence of different surrounding environments~\cite{Gonzalez:2025yjm,Mehmood:2025mrg,Alrebdi:2025kqb,Sucu:2025dco,Zhao:2025yhy,Urmanov:2025nou,Ovgun:2025ctx,Pandey:2025wnk,Ali:2025rop,Kala:2026jnv,Ahmed:2026fat,Pandey:2026aqj,Roy:2026poj,Kala:2026bdn,Mustafa:2026avz}.

Quadratic gravity provides a concrete setting for such a comparison~\cite{Stelle:1976gc,Kehagias:2009is,Salvio:2018crh}. Adding the squares of the Ricci scalar and of the Weyl tensor to the Einstein--Hilbert action introduces, besides the massless graviton, a massive spin-0 and a massive spin-2 mode, whose Yukawa potentials modify gravity below their Compton wavelengths \cite{Stelle:1977ry}. Schwarzschild remains a solution, but it is no longer the only static black hole: a second, non-Schwarzschild branch exists when the horizon radius is comparable to the Compton wavelength of the spin-2 mode \cite{Lu:2015cqa,Lu:2015psa}. The same curvature-squared terms appear in the effective action of quantum gravity, which is the setting of this Letter.

Treating general relativity as an effective field theory, the leading quantum corrections to the gravitational action are of second order in curvature. They consist of local terms with Wilson coefficients that depend on the ultraviolet completion, and non-local terms whose coefficients are fixed by the light fields and are therefore universal \cite{Barvinsky:1985an,Barvinsky:1990up}. Static, spherically symmetric black holes of the Vilkovisky--DeWitt unique effective action at this order were studied in Ref.~\cite{Calmet:2025bh}. As in quadratic gravity \cite{Lu:2015cqa,Lu:2015psa}, a horizon at $r = r_0$ is assumed and the field equations are solved as a power series about it; at large distance the solutions are expected to approach Schwarzschild, because the new degrees of freedom are massive and their contributions decay exponentially.

The near-horizon expansion settles the existence of a horizon and gives the leading horizon data, but it does not by itself describe what a distant observer sees. Observables built from light, such as the photon sphere, the shadow and the deflection angle, are fixed at a few horizon radii and depend on the normalisation of the metric at infinity. The purpose of this Letter is to compute these quantities for these black holes and to make explicit what the near-horizon data can and cannot say about them.

We first show that for static black holes the field equations reduce to those of Einstein--Weyl gravity, which fixes the mass of the spin-2 mode in terms of the renormalisation-group-invariant Weyl coupling $\chat$ (Sec.~\ref{sec:action}). We then construct the global, asymptotically flat solutions numerically (Sec.~\ref{sec:global}) and set out the optical observables and the limits of the near-horizon data (Sec.~\ref{sec:geodesics}). In Sec.~\ref{sec:results} we evaluate the observables along the branch, estimate the size of $\chat$ needed for the branch to describe astrophysical black holes, compare the shadow with the EHT image of Sgr~A$^*$ and summarise the results.

The non-Schwarzschild branch of Einstein--Weyl gravity has been studied before, including an analytic approximation to the metric \cite{Kokkotas:2017zwt}, its optical appearance with an accretion disc \cite{Cui:2024optical}, the shadow sizes across the phase space of static solutions of quadratic gravity \cite{Daas:2022iid}, and photon spheres and shadows of the charged generalisation \cite{Pravda:2024charged}; closed-form expansions of the related Schwarzschild--Bach metrics are given in Ref.~\cite{Podolsky:2018pfe}. The new elements here are the explicit dictionary between the quantum effective action and the Einstein--Weyl branch, the quantitative limits of the near-horizon data for optics, the optical observables along the continuation below the bifurcation, the weak-field formula with the black hole Yukawa amplitude, and the scale estimate for $\chat$. The continuation below the bifurcation is itself known \cite{Held:2022abx,DeFelice:2023}, and it is linearly unstable \cite{Held:2022abx}.

We use the metric signature $(+,-,-,-)$; all equations below involve only the functions $h$ and $f$ of Eq.~\eqref{eq:metric} and are independent of this choice. $\MP = (8\pi G)^{-1/2}$ is the reduced Planck mass. Except in Sec.~\ref{sec:scale} we set $G = c = \hbar = 1$, and $M$ denotes the ADM mass. The numerical work uses units $m_2 = 1$, equivalently $\MP^2/2 = 1$ and $\chat = 1/2$; because all lengths scale with $1/m_2$, a single computation covers every value of $\chat$.

\section{The effective action and its Weyl sector}
\label{sec:action}

In the Weyl basis, and dropping the Gauss--Bonnet term and the cosmological constant, the effective action reads \cite{Calmet:2025bh}
\begin{equation}
\begin{split}
\Gamma = \int \dd^4x\,\sqrt{|g|}\,\Big[&\frac{\MP^2}{2}R + \tilde c_1(\mu)\,R^2
+ \tilde c_2(\mu)\,C_{\mu\nu\alpha\beta}C^{\mu\nu\alpha\beta} \\
&+ \tilde\alpha\,R\ln\!\Big(\frac{\Box}{\mu^2}\Big)R
+ \tilde\beta\,C_{\mu\nu\alpha\beta}\ln\!\Big(\frac{\Box}{\mu^2}\Big)C^{\mu\nu\alpha\beta}\Big],
\end{split}
\label{eq:action}
\end{equation}
where $C_{\mu\nu\alpha\beta}$ is the Weyl tensor, $\tilde c_{1,2}(\mu)$ are local Wilson coefficients and $\tilde\alpha$, $\tilde\beta$ are the universal coefficients of the non-local terms. The local coefficients run with the renormalisation scale $\mu$ so as to compensate the explicit $\mu$-dependence of the non-local terms; for example $c_2(\mu) = c_2(\mu_*) - \beta \ln(\mu^2/\mu_*^2)$ in the curvature basis. Three properties of Eq.~\eqref{eq:action} restricted to static black holes, taken from Ref.~\cite{Calmet:2025bh} and from the literature on quadratic gravity, are used below. First, any static, asymptotically flat black hole of the local quadratic theory has $R = 0$ \cite{Nelson:2010ig}, and the result extends to the non-local terms. Every contribution of the $R^2$ and $R\ln(\Box/\mu^2)R$ terms to the field equations is at least linear in $R$, so these terms drop out and only the Weyl sector remains.

Second, when the metric is required to be independent of $\mu$, the non-local Weyl term enters the static field equations only through the combination
\begin{equation}
\chat \equiv \tilde c_2(\mu) + 2\tilde\beta \ln\mu ,
\label{eq:chat}
\end{equation}
which is $\mu$-independent by the running of $\tilde c_2$ (the logarithm is understood relative to a fixed reference scale). The symbol $\chat$ is our shorthand, and we take this reduction as given. Third, Schwarzschild still solves the field equations at this order, but it is no longer the only static vacuum solution, so that Birkhoff's theorem does not hold \cite{Lu:2015cqa,Lu:2015psa}.

With $R = 0$ and the replacement \eqref{eq:chat}, the static field equations are therefore those of Einstein--Weyl gravity. L\"u et al.\ \cite{Lu:2015cqa,Lu:2015psa} write this theory, in signature $(-,+,+,+)$, as
\begin{equation}
I = \int \dd^4x\,\sqrt{-g}\,\big(\gamma R - \alpha\, C_{\mu\nu\rho\sigma}C^{\mu\nu\rho\sigma}\big), \qquad
m_2^2 = \frac{\gamma}{2\alpha},
\label{eq:EW}
\end{equation}
where $m_2$ is the mass of the spin-2 mode \cite{Stelle:1977ry,Lu:2015psa}. The near-horizon coefficients of the effective-action solutions \cite{Calmet:2025bh} coincide with those of Einstein--Weyl gravity \cite{Lu:2015psa} under $\alpha \to \chat$ in units $\gamma = 1$, that is with $\MP^2/2$ set to unity; we have re-derived them independently from Eq.~\eqref{eq:EW} (Sec.~\ref{sec:global} and \ref{app:coeffs}). Restoring $\gamma = \MP^2/2$ gives
\begin{equation}
m_2^2 = \frac{\MP^2}{4\chat}.
\label{eq:m2}
\end{equation}
Because it rests on the near-horizon coefficients alone, this identification does not depend on curvature sign conventions or on the overall sign of the action, and the spin-2 mode is non-tachyonic for $\chat > 0$. All results below depend on $\chat$ only through $m_2$.

\section{Global solutions}
\label{sec:global}

\subsection{Field equations and near-horizon data}

The static, spherically symmetric metric is written as
\begin{equation}
\dd s^2 = h(r)\,\dd t^2 - \frac{\dd r^2}{f(r)} - r^2\,\dd\Omega^2 .
\label{eq:metric}
\end{equation}
We derived the static field equations of Eq.~\eqref{eq:EW} by inserting the metric \eqref{eq:metric} into the action and varying with respect to $h$ and $f$ (Weyl reduction), using SymPy. The trace of the field equations is proportional to $R$, because the Bach tensor is traceless, so $R = 0$ holds exactly. Solved for $h''$, it reads
\begin{equation}
h'' = \frac{h'^2}{2h} - \frac{h'f'}{2f} - \frac{2h'}{r} - \frac{2h f'}{r f} + \frac{2h(1 - f)}{r^2 f}.
\label{eq:R0}
\end{equation}
The variation with respect to $f$ (the $rr$ equation) contains $h'''$ and $f''$; after eliminating $h''$ and $h'''$ with Eq.~\eqref{eq:R0} it is linear in $f''$, which gives a first-order system for $(h, h', f, f')$. The expression for $f''$ is lengthy and is provided with the code. The coefficient of $f''$ vanishes where $r h' = 2h$, which is the photon sphere [Eq.~\eqref{eq:ps} below]. This is a consequence of the Bianchi identity: for a static diagonal tensor, the $r$ component of $\nabla_\mu E^{\mu}{}_{\nu} = 0$ with $E^r{}_r = 0$ and the trace condition $E^t{}_t + 2E^\theta{}_\theta = 0$ gives $(2h - r h')\,E^t{}_t = 0$, so the $tt$ equation follows from the two equations we integrate everywhere except at the photon sphere, and there by continuity. The numerator of $f''$ vanishes at the same point for all initial data we tried, so the photon sphere is a removable singularity of the system and the integration passes through it.

A non-degenerate horizon at $r = r_0$ has $h(r_0) = f(r_0) = 0$, and with $x \equiv r - r_0$ the solution is expanded as \cite{Lu:2015psa,Calmet:2025bh}
\begin{equation}
\begin{aligned}
h &= k\big[x + h_2 x^2 + h_3 x^3 + \mathcal{O}(x^4)\big], \\
f &= f_1 x + f_2 x^2 + f_3 x^3 + \mathcal{O}(x^4).
\end{aligned}
\label{eq:series}
\end{equation}
The free data are $r_0$ and $f_1$; the constant $k$ only rescales $t$. Following Ref.~\cite{Lu:2015psa} we write $f_1 = (1+\delta)/r_0$, so that $\delta = 0$ for Schwarzschild, and denote by $\delta^*$ the value on the non-Schwarzschild branch. The field equations fix the higher coefficients. At second order
\begin{equation}
\begin{aligned}
h_2 &= \frac{1 - 2f_1r_0}{f_1 r_0^2} + \frac{m_2^2\,(1 - f_1 r_0)}{4 f_1^2 r_0}, \\
f_2 &= \frac{1 - 2f_1r_0}{r_0^2} - \frac{3 m_2^2\,(1 - f_1 r_0)}{4 f_1 r_0},
\end{aligned}
\label{eq:h2f2}
\end{equation}
where $m_2^2/4 = 1/(8\chat)$ in units $\MP^2/2 = 1$. For $f_1 r_0 = 1$ the $m_2$-dependent terms cancel and $h_2 = -1/r_0$, $f_2 = -1/r_0^2$, as for $h = f = 1 - r_0/r$. The third-order coefficients, which we use as initial data, are given in \ref{app:coeffs}. The surface gravity is $\kappa = \tfrac{1}{2}\sqrt{h'(r_0)f'(r_0)} = \tfrac{1}{2}\sqrt{k f_1}$ and $T_H = \kappa/2\pi$, but only once $h$ is normalised to unity at infinity. The constant $k$, and with it $T_H$, is therefore fixed by the asymptotic behaviour of the solution, which a series about $r_0$ cannot reach; the expansion is valid only close to the horizon.

\subsection{Far field and two-sided shooting}

Asymptotically, the linearised equations about flat space admit, besides the Schwarzschild term, a Yukawa mode of the spin-2 field. Keeping only its decaying branch,
\begin{equation}
\begin{aligned}
h &\simeq 1 - \frac{2M}{r} + \frac{2S\,e^{-m_2 r}}{r}, \\
f &\simeq 1 - \frac{2M}{r} + \frac{S\,(1 + m_2 r)\,e^{-m_2 r}}{r},
\end{aligned}
\label{eq:farfield}
\end{equation}
which solves the linearised system exactly. There is no spin-0 mode because $R = 0$. Integrating outwards from the horizon, the growing mode $e^{+m_2 r}$ is excited generically and limits one-sided shooting. We therefore integrate outwards from $r = r_0(1 + 10^{-4})$, with initial data from the series \eqref{eq:series} to third order, and inwards from $r = 22/m_2$, with initial data from Eq.~\eqref{eq:farfield}, along which the growing mode decays. We match $h$, $h'$, $f$ and $f'$ at $r = 3/m_2$ by Newton iteration on the four parameters $\delta$, $k$, $M$ and $S$, for fixed $m_2 r_0$. The integrations use the DOP853 method of SciPy with relative tolerance $10^{-12}$, the Jacobian is formed by finite differences, and residuals at the matching point are below $10^{-5}$. The results for $\delta^*$, $M$ and $b_c$ are stable to the sixth significant figure under changes of the starting, matching and outer points; these and further checks are listed in the Supplementary Material. The Yukawa amplitude $S$ is less stable: because $m_2 M$ is not small, the amplitude of the decaying mode drifts with radius at $\mathcal{O}(m_2 M)$, and moving the outer point from $22/m_2$ to $18/m_2$ changes $S$ by 6\% at $m_2 r_0 = 1$. We therefore quote $S$ as defined at $r = 22/m_2$ and treat it as a fit parameter rather than a sharp charge.

\subsection{The branch}

With $\delta = 0$ we recover $h = f = 1 - r_0/r$, and the non-Schwarzschild branch meets the Schwarzschild branch at $m_2 r_0 = 0.876$ and reaches $M = 0$ at $m_2 r_0 = 1.143$, in agreement with Refs.~\cite{Lu:2015cqa,Lu:2015psa}. We follow the branch by continuation in $m_2 r_0$, using a secant predictor, from $1.143$ down through the bifurcation to $m_2 r_0 = 0.45$, and then solve afresh on a grid of spacing $0.01$. We stop at $m_2 r_0 = 0.45$ ($\delta^* = -0.85$), where the Newton iteration becomes poorly conditioned. The results are summarised in Table~\ref{tab:branch} and Fig.~\ref{fig:branch}; the metric functions of representative solutions are shown in Fig.~S1 of the Supplementary Material.

\begin{table*}[!t]
\centering
\caption{Global solutions along the non-Schwarzschild branch, in units $m_2 = 1$. $\delta^* = f_1 r_0 - 1$ (convention of Ref.~\cite{Lu:2015psa}); $M$ is the ADM mass; $\kappa$ is the surface gravity with $h \to 1$ at infinity; $S$ is the Yukawa amplitude of Eq.~\eqref{eq:farfield} defined at $r = 22/m_2$; $\delta_{\mathrm{sh}} = b_c/(3\sqrt{3}M) - 1$ is the shadow deviation of Eq.~\eqref{eq:ehtdelta}. The values are accurate to about four significant figures. Rows with $\delta^* < 0$ lie below the bifurcation at $m_2 r_0 \simeq 0.876$.}
\label{tab:branch}
\begin{tabular*}{\textwidth}{@{\extracolsep{\fill}}rrrrrrrrrrr}
\toprule
$m_2 r_0$ & $\delta^*$ & $m_2 M$ & $2M/r_0$ & $\kappa r_0$ & $\kappa M$ & $m_2 S$ & $\rph/r_0$ & $\rph/M$ & $b_c/M$ & $\delta_{\mathrm{sh}}$ \\
\midrule
0.45  & $-0.845$ & 0.622  & 2.764 & 0.019 & 0.027 & $+0.084$ & 2.769 & 2.004 & 4.348 & $-0.163$ \\
0.50  & $-0.784$ & 0.619  & 2.478 & 0.042 & 0.053 & $+0.084$ & 2.474 & 1.997 & 4.339 & $-0.165$ \\
0.60  & $-0.626$ & 0.605  & 2.017 & 0.118 & 0.119 & $+0.084$ & 2.015 & 1.998 & 4.315 & $-0.170$ \\
0.70  & $-0.430$ & 0.570  & 1.629 & 0.230 & 0.187 & $+0.079$ & 1.723 & 2.115 & 4.360 & $-0.161$ \\
0.80  & $-0.199$ & 0.508  & 1.270 & 0.372 & 0.236 & $+0.054$ & 1.567 & 2.468 & 4.644 & $-0.106$ \\
0.90  & $+0.066$ & 0.412  & 0.915 & 0.543 & 0.249 & $-0.028$ & 1.484 & 3.245 & 5.473 & $+0.053$ \\
0.95  & $+0.211$ & 0.349  & 0.735 & 0.639 & 0.235 & $-0.117$ & 1.458 & 3.968 & 6.331 & $+0.218$ \\
1.00  & $+0.363$ & 0.276  & 0.551 & 0.740 & 0.204 & $-0.263$ & 1.437 & 5.215 & 7.878 & $+0.516$ \\
1.05  & $+0.524$ & 0.191  & 0.363 & 0.849 & 0.154 & $-0.502$ & 1.420 & 7.818 & 11.20 & $+1.156$ \\
1.10  & $+0.693$ & 0.094  & 0.171 & 0.963 & 0.082 & $-0.888$ & 1.407 & 16.47 & 22.42 & $+3.315$ \\
1.143 & $+0.844$ & 0.0006 & 0.001 & 1.066 & 0.0006 & $-1.402$ & 1.398 & $\sim 2.5\times10^3$ & $\sim 3.2\times10^3$ & $\sim 6\times10^2$ \\
\midrule
Schw. & 0 & $m_2 r_0/2$ & 1 & 0.5 & 0.25 & 0 & 1.5 & 3 & $3\sqrt{3}$ & 0 \\
\bottomrule
\end{tabular*}
\end{table*}

\begin{figure*}[!t]
\centering
\includegraphics[width=\textwidth]{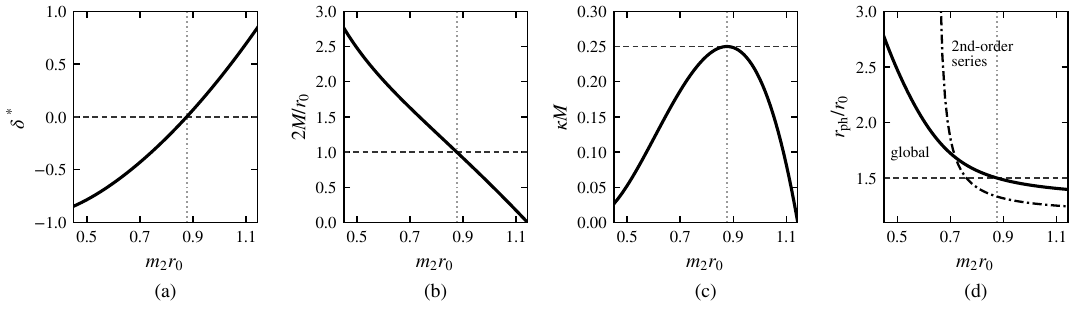}
\caption{Properties of the global solutions along the branch, $0.45 \le m_2 r_0 \le 1.143$. (a) Near-horizon parameter $\delta^*$. (b) Compactness $2M/r_0$. (c) Surface gravity at fixed ADM mass. (d) Photon-sphere radius in units of the horizon radius from the global solutions (solid) and from the second-order near-horizon estimate \eqref{eq:rph2} (dash-dotted), which diverges at $m_2 r_0 \simeq 0.64$. Dashed lines give the Schwarzschild values and the dotted vertical line marks the bifurcation at $m_2 r_0 \simeq 0.876$.}
\label{fig:branch}
\end{figure*}

The near-horizon parameter $\delta^*$ increases monotonically from $-0.845$ at $m_2 r_0 = 0.45$ to $+0.844$ at $m_2 r_0 = 1.143$ and changes sign at the bifurcation [Fig.~\ref{fig:branch}(a)]. The compactness $2M/r_0$ falls from $2.76$ to zero over the same range [Fig.~\ref{fig:branch}(b)]: above the bifurcation the horizon lies outside $r = 2M$, below it well inside. At fixed mass the surface gravity $\kappa M$, and with it $T_H M$, attains its maximum, the Schwarzschild value $1/4$, at the bifurcation and decreases on both sides [Fig.~\ref{fig:branch}(c)]: every non-Schwarzschild member of the branch is colder than the Schwarzschild hole of the same mass. Below the bifurcation $\delta^*$ approaches $-1$, the integration constant $k$ tends to zero and $\kappa M$ falls to $0.027$ at $m_2 r_0 = 0.45$, which suggests that the branch approaches a degenerate horizon as $\delta^* \to -1$; we have not followed it that far. Analyses of this branch usually consider $0.876 \lesssim m_2 r_0 \lesssim 1.143$ \cite{Kokkotas:2017zwt}, but the part with $\delta^* < 0$ has been noted before: Ref.~\cite{Held:2022abx} constructs the non-Schwarzschild solutions on both sides of the bifurcation, with a mass that grows as the horizon shrinks, as in Table~\ref{tab:branch}, and Ref.~\cite{DeFelice:2023} quotes the continuation down to $m_2 r_0 \approx 0.6$. Ref.~\cite{Held:2022abx} also finds that the non-Schwarzschild branch has a long-wavelength linear instability below the bifurcation and is free of it above. The solutions with $\delta^* < 0$ are therefore included here as the continuation of the family, not as candidates for long-lived black holes.

\section{Null geodesics and optical observables}
\label{sec:geodesics}

\subsection{Photon sphere and critical impact parameter}

\begin{figure}[!t]
\centering
\includegraphics[width=\columnwidth]{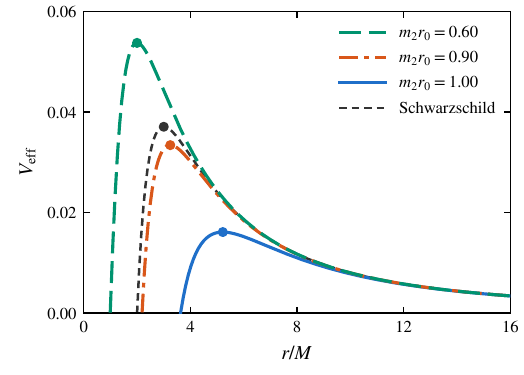}
\caption{Effective potential $V_{\mathrm{eff}} = M^2 h/r^2$ of null geodesics at fixed ADM mass for $m_2 r_0 = 1.00$, $0.90$ and $0.60$ and for Schwarzschild (short dashes); dots mark the photon spheres. Its maximum $(M/b_c)^2$ is $0.016$ at $m_2 r_0 = 1$, against $1/27 \simeq 0.037$ for Schwarzschild, and $0.054$ at $m_2 r_0 = 0.60$, where the peak also moves inwards to $2.0M$.}
\label{fig:potential}
\end{figure}

By spherical symmetry we restrict to the equatorial plane. The conserved energy and angular momentum are $E = h\,\dot t$ and $L = r^2\dot\phi$, and the null condition becomes $(h/f)\,\dot r^2 + V(r) = E^2$ with $V = h L^2/r^2$. On a circular orbit $\ddot r = -(f/2h)\,V'$, so outside the horizon circular photon orbits satisfy $V' = 0$, independently of $f$:
\begin{equation}
r\,h'(r) = 2h(r).
\label{eq:ps}
\end{equation}
The root $\rph$ is the photon sphere and the maximum of $V$; Fig.~\ref{fig:potential} shows $V_{\mathrm{eff}} \equiv M^2 V/L^2$ for three members of the branch. The critical impact parameter
\begin{equation}
b_c = \frac{\rph}{\sqrt{h(\rph)}}
\label{eq:bc}
\end{equation}
separates captured from scattered rays and gives the shadow radius; for a static observer at large radius $r_O$ the angular radius of the shadow is $\sin\alpha_{\mathrm{sh}} \simeq b_c/r_O$ \cite{Perlick:2021aok}. A constant rescaling $h \to \sigma h$, equivalent to rescaling $t$, leaves $\rph$ unchanged but changes $b_c$ by $\sigma^{-1/2}$. The shadow, like $T_H$, therefore requires the normalisation $h \to 1$ at infinity, which is not contained in the near-horizon data.

\subsection{Deflection angle}

The orbit of a ray obeys $(\dd r/\dd\phi)^2 = r^4 f\,[1/(b^2 h) - 1/r^2]$, where $b = L/E$ is the impact parameter, and the closest approach $r_m$ of a scattered ray satisfies $b^2 = r_m^2/h(r_m)$. The deflection angle is
\begin{equation}
\hat\alpha(b) = 2\int_0^1 \frac{\dd u}{\sqrt{f(r_m/u)}\,\sqrt{h(r_m)/h(r_m/u) - u^2}} \;-\; \pi ,
\label{eq:deflection}
\end{equation}
where $u = r_m/r$; we evaluate it numerically after the substitution $u = 1 - y^2$, which removes the inverse-square-root endpoint singularity. Light bending therefore tests both metric functions, whereas the photon sphere depends on $h$ alone.

For large $b$ the metric is given by Eq.~\eqref{eq:farfield}, and to first order in $M$ and $S$ the deflection angle is (\ref{app:weak})
\begin{equation}
\hat\alpha(b) \simeq \frac{4M}{b} - 3 S\, m_2\, K_1(m_2 b),
\label{eq:weak}
\end{equation}
where $K_1$ is a modified Bessel function. For a point mass in linearised Einstein--Weyl gravity $S = 4M/3$ \cite{Stelle:1977ry}, and Eq.~\eqref{eq:weak} becomes $\hat\alpha = (4M/b)[1 - m_2 b\,K_1(m_2 b)]$: since $x K_1(x) \to 1$ as $x \to 0$, the massive spin-2 mode cancels the bending at distances short compared with $1/m_2$ (see also Ref.~\cite{Accioly:2015fka}). For the black holes, $S$ is not tied to $M$.

\subsection{What the near-horizon series says about the photon sphere}
\label{sec:series}

One may ask whether the second-order data \eqref{eq:h2f2} already locate the photon sphere. Inserting $h = k(x + h_2 x^2)$ into Eq.~\eqref{eq:ps} gives
\begin{equation}
\rph^{(2)} = r_0\,\frac{2 - 2h_2 r_0}{1 - 2h_2 r_0}.
\label{eq:rph2}
\end{equation}
For Schwarzschild $h_2 = -1/r_0$ and Eq.~\eqref{eq:rph2} gives $4r_0/3$ instead of $3r_0/2$, an error of 11\%. Higher orders converge slowly. With $u = x/r_0$, Schwarzschild has $h = u/(1+u)$; truncating at order $u^n$ and solving $(1+u)h' = 2h$ gives $\rph/r_0 = 1.333$, $1.414$, $1.459$ and $1.483$ at $n = 2$, $4$, $6$ and $8$, whereas at $n = 3$ the condition becomes $u^3 + 3u^2 - 3u + 1 = 0$, which has no positive root, and the same holds at $n = 5$ and $7$; from $n = 9$ the odd truncations overshoot ($1.518$ at $n = 9$) and acquire a second, spurious root. The slow convergence is expected, since the series in $u$ has radius of convergence 1 (the pole of $u/(1+u)$ at $r = 0$) and the photon sphere sits at $u = 1/2$.

For the Einstein--Weyl solutions we evaluate Eq.~\eqref{eq:rph2} with $h_2$ from Eq.~\eqref{eq:h2f2} and $f_1$ from the global solutions. The estimate misses the exact photon sphere by 9.7~-~11.3\% for $0.80 \le m_2 r_0 \le 1.143$ (e.g.\ $1.275\,r_0$ against $1.437\,r_0$ at $m_2 r_0 = 1$). Further below the bifurcation it fails altogether [Fig.~\ref{fig:branch}(d)]: it crosses the exact curve by accident near $m_2 r_0 = 0.72$, diverges at $m_2 r_0 \simeq 0.64$, where $1 - 2h_2 r_0$ vanishes, and predicts no photon sphere outside the horizon below that. The optical properties therefore require the global solution.

\begin{figure*}[!t]
\centering
\includegraphics[width=\textwidth]{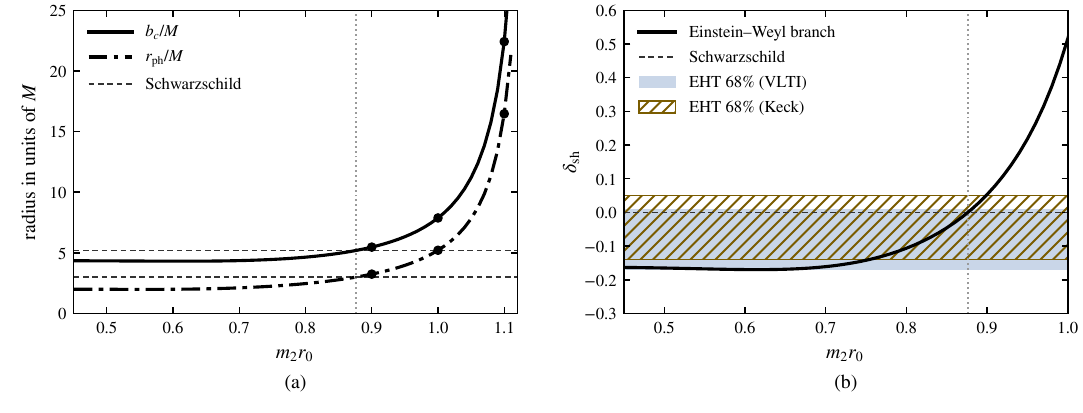}
\caption{(a) Shadow radius $b_c/M$ (solid) and photon-sphere radius $\rph/M$ (dash-dotted) along the branch in units of the ADM mass, with the Schwarzschild values (dashed); dots mark $m_2 r_0 = 0.90$, $1.00$ and $1.10$. (b) Fractional deviation $\delta_{\mathrm{sh}}$ of the shadow radius from Schwarzschild, Eq.~\eqref{eq:ehtdelta}, compared with the 68\% intervals inferred by the EHT for Sgr~A$^*$ with the VLTI (shaded) and Keck (hatched) mass-to-distance priors \cite{EHT:2022SgrA6}. The dotted vertical line marks the bifurcation. See Sec.~\ref{sec:eht} for the caveats of this comparison.}
\label{fig:shadow}
\end{figure*}

\begin{figure*}[!t]
\centering
\includegraphics[width=\textwidth]{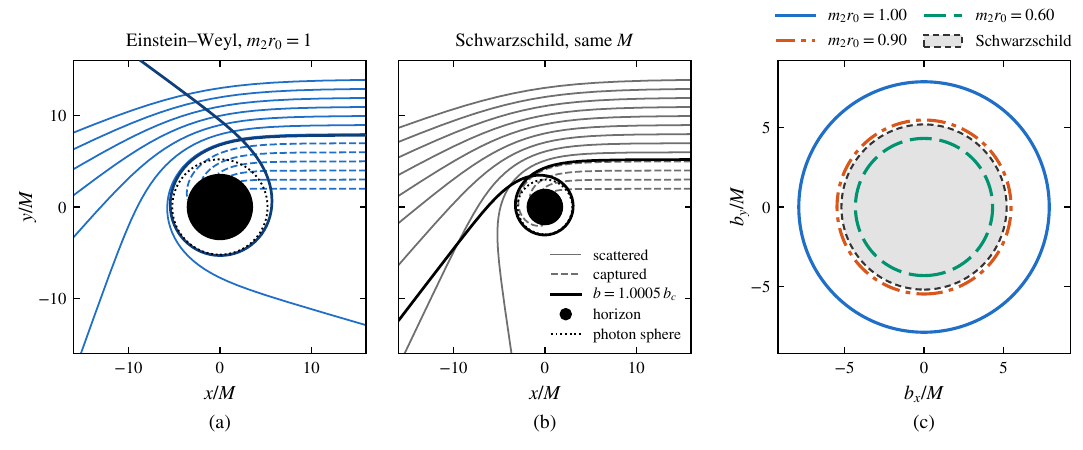}
\caption{Null geodesics and shadows at fixed ADM mass $M$. (a) Light rays in the equatorial plane of the Einstein--Weyl hole with $m_2 r_0 = 1$, in coordinates $x = r\cos\phi$, $y = r\sin\phi$, incident from the right with impact parameters $b/M = 2, 3, \dots, 14$. They are obtained by integrating the derivative of the orbit equation of Sec.~\ref{sec:geodesics}, written for $u = 1/r$, which is regular at turning points. Captured rays are dashed, scattered rays solid, and the thick ray has $b = 1.0005\,b_c$. The filled disc is the horizon and the dotted circle the photon sphere. (b) The same rays for Schwarzschild of the same mass. (c) Shadow boundaries on the sky of a distant observer, which are circles of radius $b_c$ in the plane of impact parameters $(b_x, b_y)$, for $m_2 r_0 = 1.00$, $0.90$ and $0.60$ and for Schwarzschild (shaded disc).}
\label{fig:rays}
\end{figure*}

\section{Results and discussion}
\label{sec:results}

\subsection{Photon sphere and shadow}

Each of the 72 global solutions on our grid has exactly one root of Eq.~\eqref{eq:ps} outside the horizon, so there is a single photon sphere. In units of the horizon radius it moves little above the bifurcation, with $\rph/r_0$ between 1.40 and 1.57 for $0.80 \le m_2 r_0 \le 1.143$, and moves outwards below it, to $2.77$ at $m_2 r_0 = 0.45$ [Fig.~\ref{fig:branch}(d)]. In units of the ADM mass, which is what an observer infers from orbits far away, the picture is different [Fig.~\ref{fig:shadow}(a)]. Above the bifurcation $M$ falls while $r_0$ grows, and the shadow radius at fixed mass grows rapidly, from $5.47M$ at $m_2 r_0 = 0.90$ to $22.4M$ at $1.10$ (Table~\ref{tab:branch}), compared with $3\sqrt{3}M \simeq 5.20M$ for Schwarzschild, and it diverges as $M \to 0$. The maximum of the effective potential at fixed mass, $(M/b_c)^2$, is correspondingly lower, $0.016$ at $m_2 r_0 = 1$ against $1/27$ (Fig.~\ref{fig:potential}), so rays with $5.20M < b < 7.88M$, which the Schwarzschild hole scatters, are captured. Below the bifurcation the shadow is smaller than Schwarzschild's, with a shallow minimum of $4.31M$ at $m_2 r_0 \simeq 0.62$, and the photon sphere sits close to $2.0M$ throughout $0.45 \le m_2 r_0 \le 0.65$. The shadow at fixed mass therefore ranges from $0.83$ times the Schwarzschild value to arbitrarily large multiples of it.

\begin{figure*}[!t]
\centering
\includegraphics[width=\textwidth]{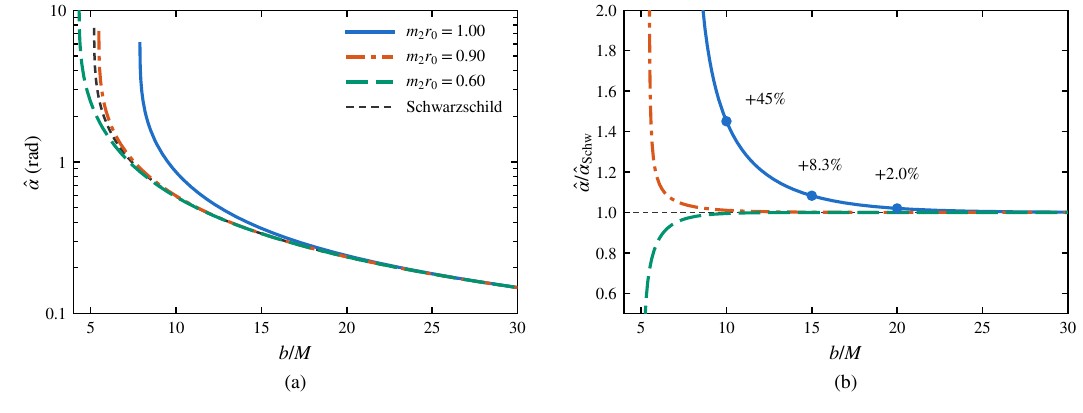}
\caption{(a) Deflection angle against impact parameter for $m_2 r_0 = 1.00$, $0.90$ and $0.60$ and for Schwarzschild of the same ADM mass (dashed), from Eq.~\eqref{eq:deflection}. (b) Ratio to the Schwarzschild deflection angle at the same impact parameter; the labelled points give the excess for $m_2 r_0 = 1$.}
\label{fig:defl}
\end{figure*}

Figure~\ref{fig:rays} illustrates these results. Panels (a) and (b) show rays traced at the same set of impact parameters around the hole with $m_2 r_0 = 1$ and around Schwarzschild of the same mass: the rays with $5.20M < b < 7.88M$ end on the horizon in the first case and escape in the second, and the ray just above each critical impact parameter circles the photon sphere about once before escaping. For a static, spherically symmetric black hole a distant observer sees the shadow as a circular disc of angular radius $b_c/r_O$, whatever the viewing direction, so the solutions differ only in its size [Fig.~\ref{fig:rays}(c)]: at the same mass the shadow of the hole with $m_2 r_0 = 1$ is $1.52$ times as wide as Schwarzschild's, that at $m_2 r_0 = 0.90$ is 5\% wider, and that at $m_2 r_0 = 0.60$ is 17\% narrower.

\subsection{Light deflection}

We evaluate Eq.~\eqref{eq:deflection} on the global metrics and compare with Schwarzschild of the same ADM mass (Fig.~\ref{fig:defl}). Each deflection angle diverges at its own shadow radius $b_c$. Above the bifurcation the Einstein--Weyl holes bend light more strongly than Schwarzschild. For $m_2 r_0 = 1$ ($m_2 M = 0.276$) the excess is 45\% at $b = 10M$, 8.3\% at $15M$, 2.0\% at $20M$, 0.50\% at $25M$ and 0.13\% at $30M$, falling roughly exponentially; for $m_2 r_0 = 0.90$ it is 16\% at $6M$ and 1.1\% at $10M$. Below the bifurcation the bending is weaker: for $m_2 r_0 = 0.60$ the ratio to Schwarzschild is $0.86$ at $b = 6M$ and $0.98$ at $8M$, and it tends to $0$ as $b$ approaches the Schwarzschild shadow radius from above, where the Schwarzschild angle diverges and the Einstein--Weyl one stays finite. In all cases departures from general relativity are confined mainly to $b \lesssim 20M$. This pattern is the one expected from Eq.~\eqref{eq:weak}: above the bifurcation $S < 0$ (Table~\ref{tab:branch}) and the Yukawa tail strengthens the bending, below it $S > 0$ and the tail weakens it. At $m_2 r_0 = 1.143$, where $m_2 M = 6.5 \times 10^{-4}$ and $m_2 S = -1.40$, the deflection is dominated by the Yukawa term and Eq.~\eqref{eq:weak} agrees with the exact integral to 1.0\% at $b = 6/m_2$, 0.19\% at $b = 8/m_2$ and 0.05\% at $b = 10/m_2$. Where $m_2 M$ is not small, as at $m_2 r_0 = 1$, terms of order $M^2$ and $MS$ matter at impact parameters of a few $M$, and Eq.~\eqref{eq:weak} should be used only in the far field.

\subsection{The scale of the Weyl coupling}
\label{sec:scale}

By Eq.~\eqref{eq:m2}, $\chat = \MP^2/(4m_2^2)$. Positive-mass non-Schwarzschild black holes exist on the branch only for $m_2 r_0$ of order unity: between $0.876$ and $1.143$ above the bifurcation \cite{Lu:2015cqa,Lu:2015psa}, and down to at least $0.45$ on the continuation with $\delta^* < 0$ computed here. Restoring $\hbar$ and $c$, this requires
\begin{equation}
\chat = \frac{1}{4\,(m_2 r_0)^2}\Big(\frac{\MP\, r_0}{\hbar c}\Big)^2 .
\label{eq:chatscale}
\end{equation}
For a horizon of solar-mass size, $r_0 = 2.953$~km, and $\MP = 2.435 \times 10^{18}$~GeV, one has $\MP r_0/(\hbar c) = 3.6 \times 10^{37}$ and hence $\chat \approx 3.3 \times 10^{74}$ at $m_2 r_0 = 1$, or $(2.5 - 4.3) \times 10^{74}$ across $0.876 \le m_2 r_0 \le 1.143$. This lies far above Wilson coefficients of order unity. Conversely, for $\chat = \mathcal{O}(1)$ the spin-2 mass is of order the Planck mass and the branch exists only for black holes of Planckian size, outside the regime $M \gg \MP$ in which the effective action can be trusted. For black holes in that regime and natural values of $\chat$, $m_2 r_0$ is enormous, whereas the mass of the non-Schwarzschild branch vanishes at $m_2 r_0 \simeq 1.143$ and is negative beyond it (we have followed the branch to $m_2 r_0 = 1.20$, where $m_2 M = -0.14$). The branch studied here therefore does not supply macroscopic black holes with positive mass unless $\chat$ is as large as Eq.~\eqref{eq:chatscale} requires. Such values conflict with laboratory tests of Newton's law. In the weak field the spin-2 mode adds to the Newtonian potential a Yukawa term of relative strength $-4/3$ and range $1/m_2$ \cite{Stelle:1977ry} (\ref{app:weak}), whereas torsion-balance experiments require a Yukawa term of gravitational strength to have a range below $56~\mu\mathrm{m}$ at 95\% confidence \cite{Kapner:2006si}. By Eq.~\eqref{eq:m2} this corresponds to $\chat \lesssim 10^{59}$, fifteen orders of magnitude below the value required for a horizon of solar-mass size.

\subsection{An illustrative comparison with the shadow of Sgr~\texorpdfstring{A$^*$}{A*}}
\label{sec:eht}

The EHT quantifies the size of the Sgr~A$^*$ shadow through the fractional deviation
\begin{equation}
\delta_{\mathrm{sh}} = \frac{b_c}{3\sqrt{3}\,M} - 1
\label{eq:ehtdelta}
\end{equation}
from a Schwarzschild black hole of the mass $M$ measured from stellar orbits (denoted $\delta$ in Ref.~\cite{EHT:2022SgrA6}), and finds $\delta_{\mathrm{sh}} = -0.08^{+0.09}_{-0.09}$ with the VLTI and $-0.04^{+0.09}_{-0.10}$ with the Keck mass-to-distance prior \cite{EHT:2022SgrA6}. Because the stars orbit at radii much larger than $1/m_2 \sim r_0$, where the Yukawa term is negligible, the dynamical mass is the ADM mass, and $\delta_{\mathrm{sh}}$ is the last column of Table~\ref{tab:branch}. Taken at face value, the 68\% intervals exclude the branch above $m_2 r_0 \approx 0.90$ (more precisely above $0.899$ for Keck and $0.881$ for VLTI) [Fig.~\ref{fig:shadow}(b)]. Below the bifurcation the shadow never shrinks by more than 17\%, so the VLTI interval admits the whole continuation, marginally at its minimum $\delta_{\mathrm{sh}} = -0.170$ near $m_2 r_0 = 0.62$, while the Keck interval requires $m_2 r_0 \gtrsim 0.75$. For comparison, Kerr black holes have $-0.075 \lesssim \delta_{\mathrm{sh}} \le 0$ \cite{EHT:2022SgrA6}, which the branch reproduces for $0.83 \lesssim m_2 r_0 \le 0.876$.

This comparison is illustrative only, for four reasons. Our solutions are static, whereas Sgr~A$^*$ presumably rotates. The EHT inference of $\delta_{\mathrm{sh}}$ relies on a calibration of the emission ring against the shadow obtained from simulated images in the Kerr metric and in selected non-Kerr metrics \cite{EHT:2022SgrA6}, not in the spacetimes studied here. The intervals are 68\% credible intervals, not exclusion limits. And for the branch to apply to Sgr~A$^*$ at all, Eq.~\eqref{eq:chatscale} requires $\chat$ of order $10^{88}$, since $r_0$ is then about $10^{10}$~m. A more complete treatment of shadows across the solution space of quadratic gravity is given in Ref.~\cite{Daas:2022iid}.

\subsection{Summary and future directions}
\label{sec:conclusions}

We have studied null geodesics and light deflection for the static black holes of the quantum effective action at second order in curvature. Their near-horizon expansion fixes the horizon, but not the photon sphere, the shadow or the Hawking temperature. Locating the photon sphere requires the metric well outside the horizon, while the shadow and the temperature also depend on its normalisation at infinity. We therefore mapped the problem onto Einstein--Weyl gravity with $m_2^2 = \MP^2/(4\chat)$ and constructed the global, asymptotically flat solutions
for $0.45 \le m_2 r_0 \le 1.143$.

Every solution has a single photon sphere. At fixed mass, the shadow radius grows from $3\sqrt{3}M$ at the bifurcation to beyond $20M$ above it, and shrinks to no less than $4.31M$ below it over the range studied, while the surface gravity is largest at the bifurcation. Light bending departs from general relativity mainly
for $b \lesssim 20M$, with a Yukawa correction from the spin-2 tail in the weak field. Subject to astrophysical uncertainties, the EHT shadow of Sgr~A$^*$ disfavours the branch above $m_2 r_0 \approx 0.90$. Independently of this comparison, the branch requires $\chat \sim 10^{74}$ for stellar-mass black holes,
and a value larger by the square of the mass ratio for supermassive ones. Both lie far above the laboratory bound $\chat \lesssim 10^{59}$, so that, if this bound applies, the branch is not realised by astrophysical black holes. Our results
should then be read as a characterisation of the strong-field optics of these solutions rather than as a prediction for observed sources.

These results open several avenues for further investigation. Rotating solutions, combined with models of the emitting plasma, are needed for a quantitative comparison with observed shadows. Solutions below the bifurcation are linearly unstable~\cite{Held:2022abx}, and their non-linear evolution and end state deserve study. Our numerics also do not resolve the limit $\delta^* \to -1$, where the surface
gravity tends to zero, and a dedicated analysis is needed to establish how the branch ends. Finally, the use of Einstein--Weyl gravity rests on reducing the non-local Weyl term to the constant $\chat$ \cite{Calmet:2025bh}, and on the effective action remaining valid for curvatures of order $m_2^2$, which is precisely the regime in which the non-Schwarzschild branch exists. Retaining the
non-local terms explicitly would test both assumptions.


\section*{Data availability}
The manuscript has no associated data, and no new datasets were generated during this study.

\section*{Acknowledgements}
The authors sincerely thank Prof. Hemwati Nandan for organizing the workshop "Beyond the Horizon: Geometry, Gravity \& Cosmic Structure", held from 2–4 November 2026 at the IUCAA Centre for Research and Development (ICARD), Department of Physics, Hemvati Nandan Bahuguna Garhwal University, Uttarakhand, India. The authors gratefully acknowledge the opportunity for scientific interaction and fruitful discussions during the workshop, which helped initiate this work. The authors RP and SK acknowledges the research facilities at the IUCAA ICARD, HNB Garhwal University.

\appendix
\renewcommand{\thesection}{Appendix~\Alph{section}}
\renewcommand{\theequation}{\Alph{section}.\arabic{equation}}

\section{Near-horizon coefficients to third order}
\setcounter{equation}{0}
\label{app:coeffs}

Substituting the series \eqref{eq:series} into $R = 0$ and the $rr$ equation and solving order by order gives the second-order coefficients \eqref{eq:h2f2} and, with $a \equiv f_1 r_0 = 1 + \delta$ and $q \equiv m_2 r_0$,
\begin{align}
h_3 r_0^2 &= \frac{1}{72\,a^4}\big[8a^3(29a - 20) + 2q^2 a (a - 1)(a - 12) \nonumber\\
&\qquad + q^4 (a - 1)(7a - 9)\big], \\
f_3 r_0^3 &= \frac{1}{72\,a^3}\big[8a^3(17a - 8) - 2q^2 a (a - 1)(5a + 12) \nonumber\\
&\qquad + q^4 (a - 1)(a + 9)\big].
\end{align}
For $a = 1$ the $q$-dependent terms vanish and $h_3 = 1/r_0^2$, $f_3 = 1/r_0^3$, as required by the expansion of $h = f = 1 - r_0/r$.

\section{Weak-field deflection angle}
\setcounter{equation}{0}
\label{app:weak}

To first order in $M$ and $S$, write the far-field metric \eqref{eq:farfield} in isotropic form, $\dd s^2 = (1 + 2\Phi)\,\dd t^2 - (1 - 2\Psi)\,(\dd\rho^2 + \rho^2 \dd\Omega^2)$, so that $h = 1 + 2\Phi$. With $r = \rho(1 - \Psi)$ the spatial part takes the form $\dd r^2/f + r^2\dd\Omega^2$ with $f = 1 - 2r\Psi'$ at this order, and matching to Eq.~\eqref{eq:farfield} gives
\begin{equation}
\Phi = -\frac{M}{r} + \frac{S\,e^{-m_2 r}}{r}, \qquad
\Psi = -\frac{M}{r} + \frac{S}{2}\,\frac{e^{-m_2 r}}{r}.
\end{equation}
The deflection of a ray with impact parameter $b$, travelling along $z$, is $\hat\alpha = \partial_b \int_{-\infty}^{\infty} (\Phi + \Psi)\,\dd z$ with $r = \sqrt{b^2 + z^2}$, the sign chosen so that attraction gives $\hat\alpha > 0$. The Newtonian part $\Phi + \Psi \supset -2M/r$ gives $4M/b$, since $\partial_b\int \dd z/r = -2/b$. For the Yukawa part, $\Phi + \Psi \supset \tfrac{3S}{2}\,e^{-m_2 r}/r$, the integral $\int_{-\infty}^{\infty} e^{-m r}r^{-1}\,\dd z = 2K_0(m b)$ and $K_0' = -K_1$ give $-3 S m_2 K_1(m_2 b)$, which is Eq.~\eqref{eq:weak}. For Stelle's linearised point-mass solution \cite{Stelle:1977ry} without the $R^2$ term, $\Phi = -(M/r)(1 - \tfrac43 e^{-m_2 r})$ and $\Psi = -(M/r)(1 - \tfrac23 e^{-m_2 r})$, which corresponds to $S = 4M/3$ in both potentials.

\bibliographystyle{unsrtnat}
\bibliography{Manuscript/mainEWBHQGEA}

\end{document}